\documentclass[%
    aps,
    prd,
    12pt,
    nofootinbib,
    amsmath,
    amssymb
]{revtex4-2}
\usepackage{xparse}

\usepackage[english]{babel}

\usepackage[a4paper,top=2cm,bottom=2cm,left=2cm,right=2cm,marginparwidth=1.75cm]{geometry}

\usepackage{amsmath,amssymb}
\usepackage{graphicx,tikz}
\usetikzlibrary{arrows.meta}
\usepackage[colorlinks=true, allcolors=blue]{hyperref}

\usepackage{orcidlink}

\usepackage{enumitem}

\usepackage{cleveref}

\Crefname{figure}{Fig.}{Figs.}
\crefname{section}{Sec.}{Secs.}
\Crefname{section}{Sec.}{Secs.}
\crefname{appendix}{App.}{Apps.}
\Crefname{appendix}{App.}{Apps.}
\crefname{subappendix}{App.}{Apps.}   
\Crefname{subappendix}{App.}{Apps.}

\usepackage{derivative}

\usepackage{csquotes}

\usepackage{mathtools}
\def\dbar{{\mkern3mu\mathchar'26\mkern-12mu \mathrm{d}}}

\DeclareDifferential{\frdif}{\dbar}

\usepackage{siunitx}

\renewcommand{\cal}[1]{{\mathcal{#1}}}

\newcommand{\la}{\langle}
\newcommand{\ra}{\rangle}

\newcommand{\ip}[2]{\left( {#1}, {#2} \right)}

\def\L{{\mathcal{L}}}
\def\M{{\mathcal{M}}}

\def\O{{\mathcal{O}}}
\def\Q{{\mathcal{Q}}}
\def\T{{\mathcal{T}}}
\def\R{{\mathcal{R}}}

\def\d{{\rm{d}}}
\def\x{{\rm{x}}}

\def\veps{{\varepsilon}}

\begin{document}

\title{Filtering the action: a variational approach to relativistic turbulence} 
\author{
Thomas Celora\,\orcidlink{0000-0002-6515-3644}$^{1,2,3}$,  %
Ian Hawke\,\orcidlink{0000-0003-4805-0309}$^4$ and %
Nils Andersson\,\orcidlink{0000-0001-8550-3843}$^4$
}

\affiliation{$^1$ Departament de Fisica,  Universitat  de  les  Illes  Balears,  Palma  de  Mallorca, E-07122,  Spain }
\affiliation{$^2$ Institute of Applied Computing \& Community Code (IAC3), Palma  de  Mallorca, E-07122,  Spain}
\affiliation{$^3$ Institute of Space Sciences (ICE, CSIC), Campus UAB, Carrer de Magrans, 08193 Barcelona, Spain}
\affiliation{$^4$ Mathematical Sciences and STAG Research Centre, University of Southampton, Southampton SO17 1BJ, United Kingdom}

\begin{abstract}
  Relativistic fluid simulations of astrophysical sources, including binary neutron star mergers, struggle to capture the turbulent length scales. Effective models such as Large Eddy Simulation closures are therefore required. The systematic errors on inferred physical parameters induced by such closures are difficult to quantify, particularly due to coordinate gauge effects. We present an approach where effective models can be constructed at the level of the action. This allows for better understanding of the induced systematic errors. It also allows for the selection of an optimal effective model.
\end{abstract}

\maketitle

\section{Introduction and motivation}

Variational methods are efficient in establishing an understanding of physical behaviour. By linking appropriate quantities such as energy to a minimal set of parameters on which it depends through the relevant action, the behaviour of the complete system can be specified without any dependence on coordinates. Key properties of the system, such as stability, can then be investigated without involving additional complexity. More complicated multiphysics behaviour can also be straightforwardly considered at the action level, with the couplings between the different physical aspects explicitly controlled.

However, in practical applications, variational approaches have key limitations. One is the measurement of the physical parameters on which the action depends from given data. In most cases this requires the construction and explicit solution of the equations of motion. This introduces problems due to boundary conditions, the coordinate system used in the solution, and (typically) the nonlinearity of the resulting equations. This is where numerical simulations tend to be required.

In fluid dynamics (or more broadly hydrodynamic-style theories), turbulent behaviour is prevalent \cite{EyinkDrivas2018compressturbulence,EyinkDrivas2018SRturbulence}. This leads to structure formation on a wide range of scales. Numerical simulation also introduces at least one scale. When the simulation scales cannot resolve all the physical scales, there is a fundamental discrepancy between the numerical prediction and the ground truth. When it is impractical for the numerical scales to cover the physics scales, a widespread approach is to numerically model an effective theory so that the numerical prediction is closer to the ground truth. This is the approach used, for example, in Large Eddy Simulation (LES) modelling. In these approaches a filtering or averaging operation is (either implicitly or explicitly) introduced, and it is understood that the numerical results model the resolved (that is, the filtered) variables in the equations of motion. An LES model, or \emph{closure} describes both the evolution of the unresolved variables, and how they couple back to the resolved variables through  modifications to the equations of motion.

Our interest is in relativistic fluids and related models, as used to describe---for example---binary neutron star mergers \cite{BaiottiRezzolla2017reviewBNS,ShibataHotokezaka2019reviewBNS,RadiceBernuzziPerego2020dynamics,kiuchiGeneralRelativisticMagnetohydrodynamics2025}. In these cases the typical gap between the physical dissipation scale and the practical numerical scale is at least three orders of magnitude \cite{RadiceHawke2024review,schmidt-brucknerLargeEddySimulations2025}. LES modelling, or similar effective approaches, is therefore essential---examples of influential papers in the neutron-star context are \cite{Radice2017GRLES,CarrascoViganoPalenzuela2020gradientSR,Vigano2020gradientGR}. However, these effective models can obscure the covariance of the results and the link to the physical parameters on which the physical action depends. In addition, as discussed in~\cite{celoraHigherlevelLargeeddyFiltering2024a}, there are many different effective models, with different physical interpretations and implications.

Understanding the impact of the chosen effective models in  numerical simulations is essential in understanding the systematic errors we feed in to parameter inference. The conceptually new approach we advance here focuses on effective models constructed by filtering the action within a variational principle. Framing the effective models at the action level allows us to interpret the modifications in terms of their impact on stability and physical parameters, without the confusion introduced by explicit coordinates. In addition, the use of filtering at the action level allows us to distinguish, at a high level, between different effective models. In essence, filtering at the action level will allow us to construct an optimal LES model.

In \cref{sec:background} we briefly review the covariant filtering construction for relativistic LES models on which we rely \cite{celoraCovariantApproachRelativistic2021}. \Cref{sec:action-filtering} will then give key results showing that filtering at the action level is meaningful. The construction of optimal actions is then discussed in~\cref{sec:optimal-closures}, with examples for relativistic hydrodynamics in~\cref{sec:example}. The discussion in~\cref{sec:discussion} will expand on possible future developments of this approach.

\section{Lagrangian filtering revisited}
\label{sec:background}

In Ref.~\cite{celoraCovariantApproachRelativistic2021} we proposed a covariant Lagrangian filtering for applications to relativistic large-eddy simulations. 
The proposed filter has two key features: 
\begin{enumerate}[label=(\roman*)]
    \item the spatial filtering is defined with respect to a fibration, i.e.\ a congruence of filtering observers $U^a$; and
    \item the filtering involves a Fermi-coordinate construction based on the worldlines of the observers $U^a$.
\end{enumerate}
The Fermi-coordinate construction allows us to formulate the relativistic filtering operation without affecting the metric sector, and to show explicitly that filtering commutes with the covariant derivative. 
At the practical level, this makes it possible to filter special-relativistic simulation data and then apply the resulting closures directly to fully general-relativistic problems. 

Let $A$ be a fine-scale field defined on the manifold $\M$, and let $\la A\ra$ denote the corresponding filtered field, defined on some manifold $\overline{\M}$. 
Given a point $x$, consider a Fermi-coordinate chart $y$ around $x$, built from the worldlines of the congruence of filtering observers $U^a$ through $x$ and a spatial triad $e_i^a(x)$. 
A point in the spatial slice (orthogonal to $U^a$) close to $x$ is then uniquely associated with three coordinates $y^i$; including the proper time along the worldline of the filtering observers $U^a$ through $x$, this gives four coordinates in total. 
Next, introduce the exponential map at $x$ on $\M$,
\begin{equation}
  \text{exp}_x v = x^a_v(1) \;,
\end{equation}
where $x^a_v(\lambda)$ is the unique geodesic through $x$ with tangent vector $v$. 
Defining the vector $y^a = y^i e_i^a$, the covariant Lagrangian filtering of Ref.~\cite{celoraCovariantApproachRelativistic2021} can be rewritten as
\begin{equation}\label{eq:FCfiltering_exponential}
  \la A\ra(x) = \int_{\Sigma_x}\d^3y\, w_x(y)\, f(y)\, A(\text{exp}_x y) \;, \quad w_x(y)= 1+ a_a(x)\,y^a + \O(y^2)\;, \quad a^a = U^b\nabla_b U^a\;. 
\end{equation}
The weight $w_x(y)$ arises from using Fermi coordinates to approximate the volume form explicitly, and $f$ is a normalized, even, low-pass filter kernel. 
Formally, this can also be written as a four-dimensional ``convolution'' with a bi-scalar on spacetime,
\begin{equation}\label{eq:FCfiltering_biscalar}
  \la A\ra(x) = \int \d^4x'\, \sqrt{-g'}\, K(x,x')\, A(x') \;, 
\end{equation}
with
\begin{equation}
    K(x,x') = \frac{1}{\sqrt{-g'}}\int_{\Sigma_x} \d^3y\, w_x(y)\, f(y)\, \delta^4(x' - \text{exp}_x y)\;.
\end{equation}
With respect to the standard inner product on spacetime, the covariant Lagrangian filtering is self-adjoint if the $K$ bi-scalar is symmetric in the distributional sense
\begin{equation}
  \left(A, \la B\ra\right) = \left(\la A\ra, B\right)  \Longleftrightarrow K(x,x') = K(x',x) \;.
\end{equation}

We can derive an expansion of the filtered field by exploiting the fact that Fermi coordinates are built from connecting geodesics. 
Since $y^b\nabla_b y^a = 0$ along the connecting geodesics, the fine-scale field under the filtering integral can be expanded as
\begin{equation}\label{eq:field_expansion_FC}
  A(\text{exp}_x y) = A + y^a \nabla_a A + \frac{1}{2}y^a y^b \nabla_a \nabla_b A + \O(y^3)\;.
\end{equation}
Using \cref{eq:field_expansion_FC} in \cref{eq:FCfiltering_exponential}, we obtain
\begin{equation}\label{eq:FCfiltering_expansion}
  \la A\ra(x) = (1+s)A + \frac{1}{2}m^{ab}\nabla_a\nabla_b A + m^{ab}a_b \nabla_a A + \O(y^3) \;, \quad \text{with } m^{ab} = \int_{\Sigma_x} \d^3y\, f(y)\, y^a y^b \;. 
\end{equation}
Here, $s$ collectively denotes the contribution of the second-order terms in the Fermi-coordinate expansion of the weight $w_x(y)$, which depends on the curvature at $x$.
The terms in this expansion can be classified according to their physical origin,
separating Newtonian, special relativistic and general relativistic contributions:
\begin{enumerate}[label=(\roman*)]
    \item \emph{Newtonian.} The term $\tfrac{1}{2}\,m^{ab}\nabla_a\nabla_b A$ is the only
    contribution with a counterpart in an analogous Newtonian expansion. For an even filter kernel the first moment vanishes, so all terms involving first derivatives of $A$
    drop out in the Newtonian limit.
    \item \emph{Special relativistic.} The term $m^{ab}a_b\nabla_a A$ survives despite
    being first order in derivatives. It is a direct consequence of the four-acceleration
    of the filtering observer congruence.
    \item \emph{General relativistic.} The term $sA$ originates from the second-order
    corrections to the volume factor in the Fermi-coordinate expansion. As these
    depend on the curvature, it is a purely general relativistic correction.
\end{enumerate}

\subsection{Lagrangian filtering is not self-adjoint}\label{subsec:lagrangian_not_selfadjoint}

A natural question is whether the filtering operation is self-adjoint. As we aim to formulate the filtered problem at the level of the action, i.e. as a filtered Lagrangian density integrated over spacetime, self-adjointness would imply that the filtered action is numerically equal to the unfiltered one.

To show that our Lagrangian filtering is \emph{not} self-adjoint, we use the expansion in \cref{eq:FCfiltering_expansion} and focus on the second and third terms.
Starting with the second term, we define
\begin{equation}
  \L_1 A \doteq \frac{1}{2}m^{ab}\nabla_a\nabla_b A \;.
\end{equation}
Assuming that the fields fall off at the boundaries and integrating by parts twice, we obtain its adjoint,
\begin{equation}
  \L_1^\dagger A = \frac{1}{2}\nabla_a\nabla_b (m^{ab}A) = 
  \L_1 A + \left( (\nabla_b m^{ab})\nabla_a + \frac{1}{2}\nabla_a\nabla_b m^{ab}\right)A\;.
\end{equation}
For the third term, analogous steps give
\begin{equation}
  \L_2 A \doteq m^{ab}a_b \nabla_a A \quad \Longrightarrow \quad \L_2^\dagger A = - \L_2 A - \nabla_a(m^{ab}a_b)A\;. 
\end{equation}
Since the first term in \cref{eq:FCfiltering_expansion} is manifestly self-adjoint, we restrict attention to $\L = \L_1 + \L_2$ and construct its self-adjoint and anti-self-adjoint parts,
\begin{equation}
  \L_S = \frac{1}{2} (\L + \L^\dagger) \;, \quad \L_A = \frac{1}{2} (\L - \L^\dagger)\;,
\end{equation}
which yields
\begin{equation}
  \L_A A = X^a\nabla_a A + \frac{1}{2}(\nabla_a X^a) A \;, \quad \text{with } X^a = m^{ab}a_b  - \frac{1}{2}\nabla_b m^{ab}\;. 
\end{equation}
For an isotropic filter kernel, $m^{ab} = \mu_2 (g^{ab} + U^a U^b)$, where $\mu_2$ is the second moment of the kernel
\begin{equation}
  X^a = \frac{1}{2}\mu_2 (a^a - \theta U^a) + \perp^{ab}\nabla_b \mu_2\;, 
\end{equation}
where $\theta = \nabla_a U^a$ is the expansion of the congruence---we also stress that the acceleration $a^a$ is orthogonal to $U^a$ and hence the two terms in the bracket cannot cancel out.
This shows that, even if we take $\mu_2$ to be constant along the congruence---generically, we do not expect this to be the case---$\L_A$ vanishes, and the Lagrangian filtering is self-adjoint (at this order), only when the filtering observers congruence is both non-accelerating and non-expanding.

\section{Lagrangian action filtering}
\label{sec:action-filtering}

Having recast Lagrangian filtering in more abstract terms, we now turn to the core of this work: Developing a variational formulation of the filtered problem for relativistic fluids. 
We first briefly review the variational approach to relativistic multi-fluid systems (cf. \cref{subsec:multifluid_recap}).
We then show that the covariant Lagrangian filtered problem can be formulated at the action level, i.e. that there is an action whose Euler--Lagrange equations are the filtered equations (cf. \cref{subsec:action_filter}).
Finally, we discuss the closure problem in this new framework (cf. \cref{subsec:action_closure}).

\subsection{Setting the stage: multi-fluid action formulation}\label{subsec:multifluid_recap}

As is well known, invariance under infinitesimal diffeomorphisms (general covariance) implies that the stress-energy tensor is conserved. 
To show this, recall that any tensor field varies under an infinitesimal diffeomorphism $\xi$ via the Lie derivative; for the metric in particular,
\begin{equation}
  \delta_\xi g_{ab} = \L_\xi g_{ab} = 2 \nabla_{(a}\xi_{b)}\;.
\end{equation}
Thus, for any action $S$ 
\begin{equation}
  S = \int_\M L = \int_\M \sqrt{-g}\L \d^4x\;,
\end{equation}
an infinitesimal diffeomorphism $\xi$ induces the following variation of the action,
\begin{equation}
  \delta_\xi S = - \int_\M \sqrt{-g}(\nabla_a T^{ab}) \xi_b \d^4 x \;, \quad \text{with } T^{ab} = \frac{2}{\sqrt{-g}} \frac{\delta
  (\sqrt{-g}\L)}{\delta g_{ab}}\;.
\end{equation}
Requiring the action to be invariant under infinitesimal diffeomorphisms then yields stress-energy conservation as a Noether identity. 

The above applies equally to fluid actions. 
For a single ideal fluid, stress-energy conservation yields the energy equation and the Euler equation. 
However, stress-energy conservation alone is not the whole story.
Suitable equations of motion can be generated using a convective variational principle~\cite{anderssonRelativisticFluidDynamics2021}.
The idea is to introduce a \emph{reference space}: a three-dimensional, time independent manifold $\mathcal X$ representing the state of the matter, whose coordinates $X^A$ are Lie-dragged with the flow. 
The baryon current $n^a$ can then be ``mapped'' to the reference space via its dual three-form
\begin{equation}
  n_{abc} = \veps_{abcd}n^d \;, \quad n_{abc} = n_{ABC} \Psi^A_{\;,a} \Psi^B_{\;, b} \Psi^C_{\;, c} \;, \quad \Psi^A_{\;, a} = \nabla_a X^A \;.
\end{equation}
The reference-space construction formalizes the idea that the fundamental fields are the fluid worldlines; variations of fluid quantities must therefore be obtained from underlying variations of the respective worldlines. 

Taking a single (multi-constituent) ideal fluid as an explicit example, the fluid action is
\begin{equation}
  S[X^A] = \int_\M \sqrt{-g}\Lambda(n,s)\d^4x \;, \quad \Lambda = -\veps(n,s) \;,
\end{equation}
where the particle and entropy fluxes are parallel to each other, $n^a=nu^a$ and $s^a = su^a$.
We can then introduce the notion of a worldline displacement $\xi$ (not to be confused with the generic infinitesimal diffeomorphism above), and consequently a convective Lagrangian variation $\Delta = \delta + \L_\xi$ such that $\Delta X^A=0$. 
In the simple case of a single (multi-constituent) ideal fluid there is only one reference space, one set of worldlines, and one displacement field $\xi^a$; the convective variations can then be written as
\begin{subequations}\label{eq:n_ua_convective_variations}
\begin{align}
    \delta n &= - \nabla_a (n\xi^a) - n u_a u^b\nabla_b\xi^a + \frac{n}{2}\perp^{ab}\delta g_{ab} \;, \\
    \delta u^a &= \perp^a_b (u^c\nabla_c\xi^b - \xi^c\nabla_cu^b) + \frac{1}{2} u^au^bu^c\delta g_{bc} \;, 
\end{align}    
\end{subequations}
with an analogous expression for $\delta s$. 
We then define the convective constraint operator as
\begin{equation}
    \cal C: \xi^b \to \Phi = \begin{pmatrix}
        \delta n \\ \delta u^a \\ \delta s 
    \end{pmatrix} = \begin{pmatrix}
        -n \nabla_b + (\nabla_b n) - nu_bu^c \nabla_c \\
        \perp^a_b u^c \nabla_c - \perp^a_c (\nabla_b u^c) \\ 
         -s \nabla_b + (\nabla_b s) - su_bu^c \nabla_c
    \end{pmatrix} \xi^b
\end{equation}
and rewrite the convective variation of the fluid action as (collecting all metric terms  together, including those arising from \cref{eq:n_ua_convective_variations})
\begin{equation}
  \delta_\xi^{conv} S = \left(\frac{\delta {S}}{\delta\Phi}, \cal C(\xi^i)\right) + \left(\frac{\delta {S}}{\delta g_{ab}}, \delta g_{ab}\right)= \left(\cal C^\dagger\frac{\delta { S}}{\delta\Phi}, \xi^i\right)+ \left(\frac{\delta {S}}{\delta g_{ab}}, \delta g_{ab}\right)\;. 
\end{equation}
Following the steps discussed extensively in Ref.~\cite{anderssonRelativisticFluidDynamics2021}, we arrive at 
\begin{equation}
  \delta_\xi^{conv}( \sqrt{-g}\Lambda ) = \sqrt{-g} \left\{f_a\xi^a + \frac{1}{2}T^{ab} \delta g_{ab}\right\}\;,
\end{equation}
where
\begin{equation}
  f_a = 2n^b\nabla_{[b}\mu_{a]} + 2s^b\nabla_{[b}\theta_{a]} \;, \quad \mu_a = \frac{\partial\Lambda}{\partial n^a} \;, \quad \theta_a = \frac{\partial\Lambda}{\partial s^a} \;, 
\end{equation}
and 
\begin{equation}
  T^{ab} = (\Lambda - n^c\mu_c - s^c\theta_c)g^{ab} + n^a\mu^b + s^a\theta^b = (p+\veps)u^au^b + p g^{ab}\;. 
\end{equation}
We stress that, from the variational principle perspective, the equations of motion of hydrodynamics are $f_a = 0$, while the metric equations are the Einstein equations (provided the geometric sector is described by the Einstein-Hilbert action). 
At the same time, it is easy to show the identity 
\begin{equation}
  \nabla_aT^{ab} = - f^b \;,
\end{equation}
meaning that stress-energy conservation  follows as an identity on shell (i.e.,\ when the fields are evaluated on solutions of the field equations). 

The elegance of this theoretical framework becomes evident in the context of multiple interpenetrating fluids, such as two-fluid plasmas or superfluids. 
While we have briefly reviewed the reference space construction in the context of a multi-constituent single fluid, the formalism is readily extended to multi-fluids, where individual species flow with respect to one another. 
In such cases, we introduce a reference space with coordinates $X^A_\x$ for each fluid (with label x), so that each fluid current (e.g.,\ the baryon current $n^a$ or the entropy current $s^a$) can then be mapped to the corresponding reference space via dual three-forms,
\begin{equation}
  n^\x_{abc} = \veps_{abcd}n_\x^d \;, \quad n^\x_{abc} = n^\x_{ABC} \Psi^A_{\x, a} \Psi^B_{\x, b} \Psi^C_{\x, c} \;, \quad \Psi^A_{\x, a} = \nabla_a X^A_\x \;.
\end{equation}

As a final observation, while the convective variational principle is usually written in terms of the convective Eulerian variation, the same fluid equations of motion can be formulated directly in terms of Lagrangian variations,
\begin{equation}
    \Delta S = \delta_\xi^{conv} S  + \int_{\cal M} \cal L _\xi L = \delta_\xi^{conv} S + \int_{\cal M} d(i_\xi L) = \delta_\xi^{conv} S + \int_{\partial {\cal M}} i_\xi L \;, 
\end{equation}
where the Lagrangian density $L$ is regarded as a differential form on $\cal M$, $i_\xi L$ is the interior product of $L$ with the vector field $\xi$, and we used Cartan's ``magic formula'' for the Lie derivative. 
The two variations differ only by boundary terms, which are neglected here.

\subsection{Variational formulation of Lagrangian filtering}\label{subsec:action_filter}

% figures/fibration_fig.tex  --  use with \input{figures/fibration_fig}
% Needs in the main preamble:  \usepackage{amsmath,tikz}
% (tikz libraries and colours are loaded/defined here, so nothing else is required)

\definecolor{figfine}{RGB}{90,70,255}
\definecolor{figured}{RGB}{160,30,50}
\definecolor{figteal}{RGB}{0,110,130}

\begin{figure}%[tbp]
\centering
\begin{tikzpicture}[>=Stealth,font=\large,scale=0.7,transform shape]

% ---- tilt of U^a: U^a ~ (-\tilt, 1); Sigma ~ (1, -\tilt) (Minkowski-orthogonal) ----
\pgfmathsetmacro{\tilt}{0.1}

% ---- filter-width band on Sigma (behind everything) ----
\fill[figteal!40]
  ({-2.3+0.12*\tilt},{ 2.3*\tilt-0.12}) --
  ({ 2.3+0.12*\tilt},{-2.3*\tilt-0.12}) --
  ({ 2.3-0.12*\tilt},{-2.3*\tilt+0.12}) --
  ({-2.3-0.12*\tilt},{ 2.3*\tilt+0.12}) -- cycle;

% ---- fine worldlines: wiggly, blue ----
\foreach \i in {-5,...,4}{
  \draw[figfine,thick,smooth,samples=100,variable=\y,domain=-3.2:3.2]
    plot ({1.3*(\i+0.5) + 0.15*sin(150*\y + 47*\i)}, {\y});
}
\node[figfine,anchor=north west] at (-6.9,4.2) {fine worldlines $u^a$};

% ---- filtering observers U^a: black, vary slowly, tilted by \tilt ----
\foreach \x/\a in {-3.9/-0.30, 0/0.40, 3.9/0.28}{
  \draw[black,very thick,smooth,samples=80,variable=\y,domain=-3.2:2.2,
        -{Stealth[length=3.2mm]}]
    plot ({\x + \a*(cos(55*\y)-1) - \tilt*\y}, {\y});
}

\node[black,align=right,anchor=north east] at (6.9,4.8)
  {filtering observers $U^a$,\\ labels $X^A$};

% ---- Sigma label below the shaded slice ----
% \node[anchor=north,inner sep=2pt] at (2.55,{-2.55*\tilt-0.12}) {$\Sigma$};
\node[figteal,anchor=north,inner sep=2pt] at (2.55,{-2.55*\tilt-0.12}) {$\Sigma$};

% ---- vectors at the central observer ----
\draw[black,very thick,-{Stealth[length=2.6mm]}] (0,0) -- ({1.5*\tilt},1.5);
\node[above,inner sep=1.5pt] at ({-1.5*\tilt+0.02},1.45) {$U^{a}$};
\draw[figured,very thick,-{Stealth[length=2.6mm]}] (0,0) -- (0.95,1.5);
\node[figured,right,inner sep=2pt] at (0.98,1.5) {$\tilde u^{a}$};
% u^a: tangent to the fine worldline where it crosses Sigma (valid for \tilt=0.2)
\draw[figfine,thick,-{Stealth[length=2.4mm]}] (1.922,-0.384) -- (2.462,1.016);
\node[figfine,right,inner sep=2pt] at (2.49,1.016) {$u^{a}$};

% ---- filter width, parallel to Sigma ----
\draw[figteal,<->] (-2.3,{-3.9+2.3*\tilt}) --
  node[below,sloped] {filter width $\sim\lambda$ (on $\Sigma$)}
  (2.3,{-3.9-2.3*\tilt});

\end{tikzpicture}
\caption{Sketch of the covariant Lagrangian filtering. The fine fluid worldlines
(blue, $u^a$) and the filtering observers $U^a$ (black) each define a reference space; the observer worldlines vary only on scales comparable to the filter width $\lambda$. Filtering is carried out on the slice $\Sigma$ orthogonal to $U^a$ over a region of size $\sim\lambda$ (shaded). The figure also shows the Favre filtered observer $\tilde u^a$, namely the unit vector parallel to $\la n^a\ra$.}
\label{fig:filtering_observer_ref_space}
\end{figure}
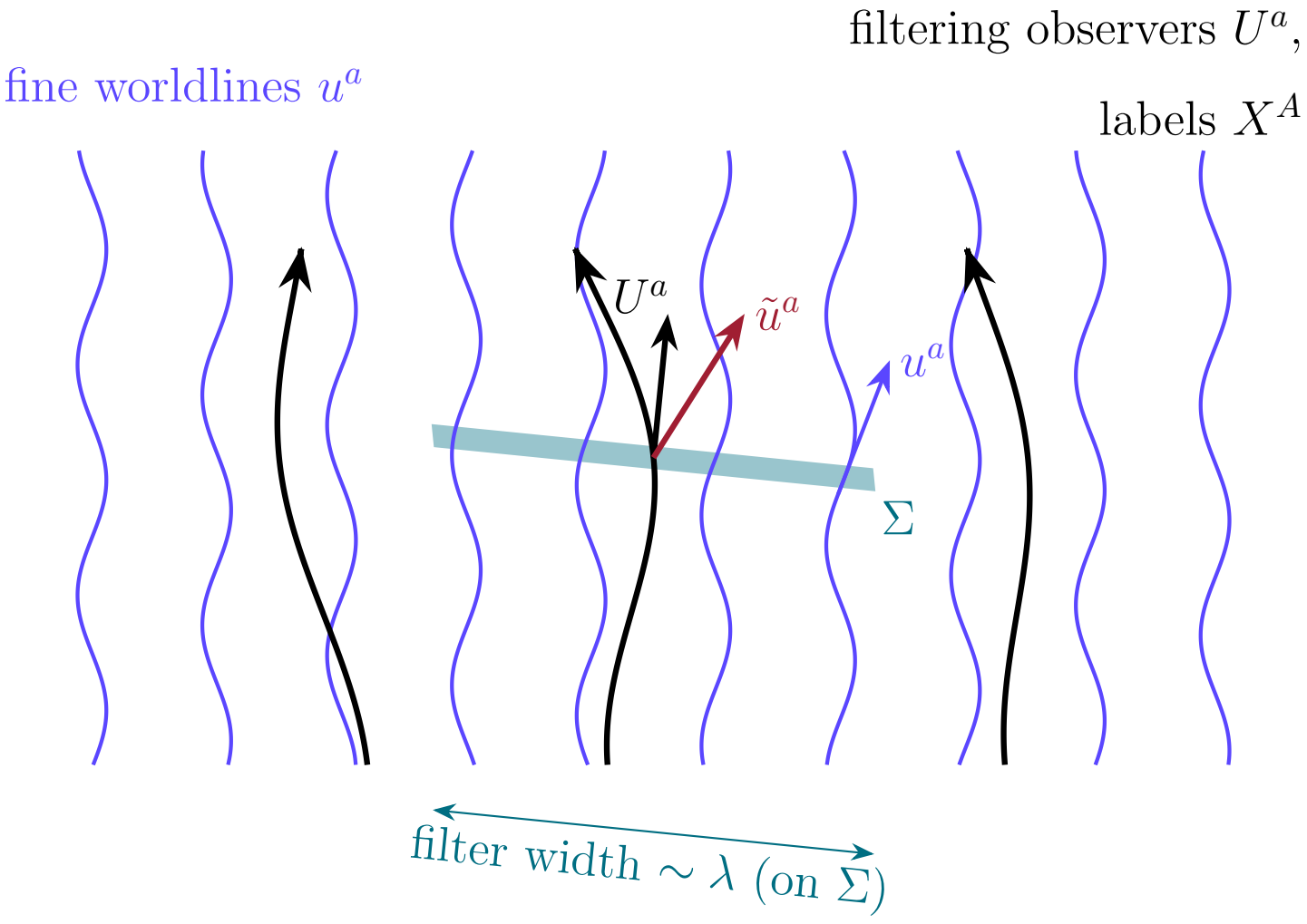
We recall that a key feature of the covariant Lagrangian filtering of Refs.~\cite{celoraCovariantApproachRelativistic2021,celoraCovariantApproachRelativistic2024a} is that it is performed on hypersurfaces orthogonal to the filtering observer.
As such, Lagrangian filtering of matter fields $\phi$, which are functions of the reference-space coordinates $X^A$, can equivalently be carried out in matter space,
\begin{equation}
    \la\phi\ra (\tau, x^i) = \int_{\Sigma_x} d^3y\, w_x(y)\, f(y^i)\, \phi(\tau, x^i + y^i) = \int_{\Sigma_X} d^3Y\, G(Y)\, \phi(\tau, X^A+Y^A)  \;,
\end{equation}
where
\begin{equation}
    G(Y^A) = w_x(y^i(Y^A))\, f(y^i(Y^A)) \left|\text{det}\frac{\partial y^i}{\partial Y^A}\right| \;,
\end{equation}
and $\Sigma_X$ is the image of $\Sigma_x$ under the reference-space map. 

Given the Lagrangian nature of the filtering operation, we observe the following. 
(i) The Lagrangian labels (and their derivatives) do not change under the Lagrangian variation, $\Delta X^A =\Delta \Psi^A_a=0$. 
(ii) The shifted matter coordinates $Y^A$ are constructed using the labels $X^A$ as reference, so that $\Delta Y^A=0$ (and consequently $\Delta d^3Y=0$). 
(iii) The matter-space filter kernel $G$ depends only on $Y^A$ and $\Psi^A_a$, so that $\Delta G = 0$.
It follows that Lagrangian filtering commutes with the Lagrangian variation,
\begin{equation}
    \Delta \la\phi\ra = \int d^3Y\, G(Y)\, \Delta \phi(\tau, X^A+Y^A) = \la\Delta \phi\ra \;.
\end{equation}
In particular, for a Lagrangian density constructed from the matter fields and the metric,
\begin{equation}
    \la\Delta L\ra = \Delta \la L\ra \;, 
\end{equation}
where we have used the fact that the covariant filtering of Ref.~\cite{celoraCovariantApproachRelativistic2021} is metric compatible.

We then define the effective filtered action as 
\begin{equation}\label{eq:filtered_action_def}
  \overline{S} = \int_{\overline{\M}} \la\sqrt{-g}\Lambda\ra\, d^4x \;,
\end{equation}
and consider its Lagrangian convective variation,
\begin{equation}
  \Delta_\xi \overline{S} = \int_{\overline{\M}} \Delta_\xi \la\sqrt{-g}\Lambda\ra\, d^4x = \int_{\overline{\M}} \la \Delta_\xi (\sqrt{-g}\Lambda)\ra\, d^4x = \int_{\overline{\M}} \la \sqrt{-g} f_a\xi^a + \frac{\sqrt{-g}}{2}T^{ab} \delta g_{ab}\ra \;.
\end{equation}
Since we are considering variations of the filtered action, we take the displacement field $\xi$ to be a resolved displacement, that is, one that varies only on scales larger than the filtering scale $\lambda$. 
As a result, we may write 
\begin{equation}
  \la A\xi \ra = \la A\ra\xi \;,
\end{equation}
with an analogous expression for the metric variations, which are slowly varying by construction in the Fermi-coordinate framework.
Then
\begin{equation}
   \Delta_\xi \overline{S} =\int_{\overline{\M}} \sqrt{-g}\la  f_a\ra \xi^a + \frac{\sqrt{-g}}{2}\la T^{ab}\ra \delta g_{ab} \;, 
\end{equation}
showing that the action in \cref{eq:filtered_action_def} generates the covariantly filtered equations of motion. 
This establishes one of our key results: the existence of a variational formulation for the covariantly filtered equations.

Finally, we note that if the covariant filtering operation were self-adjoint (in \cref{subsec:lagrangian_not_selfadjoint} we showed it is not), then
\begin{equation}
  \overline{S} = \int_{\overline{\M}} \la\sqrt{-g}\Lambda\ra\, d^4x = \int_{\overline{\M}} \sqrt{-g}\Lambda\, d^4x \;,
\end{equation}
that is, the filtered and fine-scale actions would take the same numerical value when evaluated on identical resolved fields. 
The specific numerical value of an action is, however, irrelevant: what matters are the variations considered and the response of the action to them.

\subsection{Action closure, formally}\label{subsec:action_closure}

We have shown that the covariant Lagrangian filtered problem can be cast as a variational problem. This is an important conceptual step, but it does not resolve the closure problem. For non-linear systems, the filtered fields generically do not satisfy the original equations. A central goal of large-eddy modelling is  to determine how the original equations must be modified so that the filtered fields satisfy them. Here we revisit this question from the perspective of action-based filtering.

To discuss the closure problem at the action level, we expand the filtered problem around the fine-scale equations and action. 
To this end, we consider the fine-scale, unfiltered action evaluated on resolved variables. 
For the single-fluid action above, this reads
\begin{equation}
  \tilde S_0 = \int_{\overline \M} \sqrt{-g}\Lambda(\tilde n, \tilde s)\d^4x\;, \quad \Lambda(\tilde n, \tilde s) = -\tilde\veps \;.
\end{equation}
The equations of motion obtained by varying this action are the original equations evaluated on the filtered fields,
\begin{equation}
  \delta_\xi^{conv}\tilde S_0 = \int_{\overline \M}\sqrt{-g} \left\{f_a\xi^a + \frac{1}{2}T^{ab} \delta g_{ab}\right\}\d^4x\;.
\end{equation}
While we can write down these equations, we know that they are not satisfied by filtered solutions of the fine-scale equations, unless the equations are linear in the fields. 
Nonetheless, we can expand the filtered problem around $\tilde S_0$,
\begin{equation}\label{eq:filtered_S_expanded}
  \delta_\xi^{conv}\overline{S} - \delta_\xi^{conv}\tilde S_0 = \int_{\overline \M}\sqrt{-g} \left\{(\la f_a\ra - f_a)\xi^a + \frac{1}{2}(\la T^{ab}\ra - T^{ab}) \delta g_{ab}\right\}\d^4x\;.
\end{equation}

Using the filtering expansion in \cref{eq:FCfiltering_expansion}, we can formally write 
\begin{subequations}\label{eq:filtered_Tab_fa_expanded}
\begin{align}
  \la f_a\ra -f_a &= sf_a + \frac{1}{2}m^{bc}\nabla_b\nabla_cf_a + m^{bc}a_b \nabla_c f_a + \O(y^3) \;, \\
  \la T^{ab}\ra - T^{ab} &= s T^{ab} + \frac{1}{2}m^{bc}\nabla_b\nabla_cT^{ab} + m^{bc}a_b \nabla_c T^{ab} + \O(y^3) \;.
\end{align}
\end{subequations}
This expansion is, however, only formal. It does not by itself provide a closure, nor does it indicate which action should be used to construct the closure terms.
Furthermore, it depends implicitly on the fine-scale fields through $m^{ab}$, since the latter depends on the connecting geodesics of the Fermi-coordinate construction, and hence on $\Sigma_x$.
Nonetheless, we can use it to argue that, generically, we may aim to solve the closure problem (for any quantity or equation) by writing it as an expansion in terms of the resolved fields,
\begin{equation}\label{eq:wild_guess}
  \la T^{ab}\ra = (1+s)T^{ab}(\tilde \Phi_A) + F_1^{A\, a}\nabla_a \tilde \Phi_A + F_2^{A\, ab}\nabla_a\nabla_b \tilde \Phi_A + \O(y^3)\;, \quad \tilde \Phi_A = (\tilde \veps, \tilde p, \tilde u^a)_A \;,
\end{equation}
where the expansion coefficients $F_1^{A\, a}$ and $F_2^{A\, ab}$ are unknown. 
In fact, the expansion in \cref{eq:filtered_Tab_fa_expanded} must be interpreted as an expansion around a spacetime point $x$. 
The closure problem then consists of converting these coefficients from unknown functions of $x$ into known functions of $\tilde \Phi_A$ and its derivatives.

\section{Optimal closures}
\label{sec:optimal-closures}

Given the closure problem as stated in \cref{subsec:action_closure}, we can follow one of two general strategies:
\begin{enumerate}[label=(\roman*)]
    \item train a neural network to learn directly the functions $F_1^{A\,a}$ and $F_2^{A\,ab}$ defined in the previous section, specific to the quantities of interest \cite{CookBernuzzi2026NNLES}; or
    \item generate a family of differential operators according to some logic that allows us to interpret their physical meaning (an explicit example is given below).
\end{enumerate}
Whichever strategy is chosen to generate the family of operators, the corresponding coefficients must be calibrated against specific filtered data.

Let us now discuss a general strategy for identifying \emph{optimal} closure coefficients.
We start by assuming that the action can be written as an expansion of the form
\begin{equation}\label{eq:action_expansion}
    {S}_a = {S}_0 + \sum_i a_i {S}_i \;,
\end{equation}
where $S_0$ is some given base action (for example, the unfiltered action) and the $S_i$ are additional terms weighted by  coefficients $a_i$. 
Since the Euler--Lagrange equations depend linearly on the action, they inherit the same structure. 
Varying each $S_i$ yields a corresponding contribution to the field equations, and we therefore associate to each term in the expansion a corresponding operator,
\begin{equation}\label{eq:operator_expansion}
    \mathcal{L}_a = \mathcal{L}_0 + \sum_i a_i \mathcal{O}_i \;.
\end{equation}
Next, we consider the space of filtered functions
\begin{equation}
    \mathcal{Y} = \{ y : y = \la y \ra\} \;,
\end{equation}
equipped with an inner product (for instance, the standard inner product defined on $\overline{\M}$).
Given some filtered data $\bar y \in \mathcal{Y}$, we introduce the quadratic form (cost function)
\begin{equation}
    J_a = \| \L_a \bar y  \|^2 = \ip{\L_a \bar y }{\L_a \bar y } \;.
\end{equation}
The optimal closure is the one that minimizes $J_a$ with respect to the expansion coefficients $a_i$.
Inserting the expansion \cref{eq:operator_expansion}, the stationarity condition reads
\begin{equation}
    0 = \frac{1}{2}\pdv{J_a}{a_i}
      = \ip{\L_0 \bar y }{\mathcal{O}_i \bar y }
      + \sum_{k=1}^{N} a_k \ip{\mathcal{O}_k \bar y }{\mathcal{O}_i \bar y } \;.
\end{equation}
The optimal coefficients $a_i$ are therefore obtained by solving the (generically over-determined) linear system
\begin{equation}
    G_{ik}\, a_k = b_i \;, \qquad
    b_i = - \ip{\L_0 \bar y }{\mathcal{O}_i \bar y } \;, \qquad
    G_{ik} = \ip{\mathcal{O}_i \bar y }{\mathcal{O}_k \bar y } \;.
\end{equation}

\section{Relativistic eddy viscosity example}
\label{sec:example}

To illustrate the, so far rather abstract, discussion  we now consider an explicit example: a relativistic, single-fluid, unmagnetised model. Before doing so, we briefly recall how analogous filtered systems are treated at the Newtonian level, in order to highlight the key differences with the relativistic problem.

Newtonian turbulence is often studied under the assumption of incompressibility. The Leray projection then restricts solutions of the Euler equation to the subspace of divergence-free fields, and the pressure satisfies an elliptic constraint equation that can be solved for any given divergence-free velocity field. 
The thermodynamic potentials are therefore not needed to evolve the flow, and act as passive scalars advected by it. 
This is crucial as the Gibbs relation linking the thermodynamic potentials is generically nonlinear, and hence affected by filtering, but this complication remains hidden because the filtered pressure simply acts as the Lagrange multiplier enforcing a divergence-free filtered flow.

No analogous argument is available in relativity, for two reasons: i) in practice, incompressibility does not simplify the problem, as we show below; and ii) it is a questionable assumption in itself, particularly for compact binary mergers. 
The key Newtonian simplification is that both the fine-scale and the filtered flow are divergence free.
This no longer holds in relativity because of the ``normalization issue'': since $\la u^a\ra$ is not unit normalized, and thus cannot serve as a four-velocity, we define the filtered four-velocity from the filtered baryon current $n^a = nu^a$ as
\begin{equation}
    \tilde u^a = \la n^a\ra / \tilde n \;, \quad \tilde n^2 = -g_{ab}\la n^a\ra\la n^b\ra \;.
\end{equation}
For constant $n$ this gives
\begin{equation}
    \la n^a\ra = n \la u^a\ra\; \Longrightarrow \tilde u^a  = \frac{n}{\tilde n}\la u^a\ra = \frac{\la u^a\ra}{\la u \ra^2} \;,
\end{equation}
and hence
\begin{equation}
    \nabla_a \tilde u^a = 2\frac{\la u_a\ra\la u^b\ra \nabla_b\la u^a\ra}{\la u \ra^2} \neq 0\;,
\end{equation}
since the orthogonality between four-velocity and four-acceleration relies on unit normalization. Likewise, incompressible, barotropic models, though tempting as a first simplification, are ill-suited to the relativistic setting: the filtered energy density $\la\varepsilon\ra$ is not the time-time component of $\la T^{ab}\ra$ as measured by $\tilde u^a$, so it does not represent an energy and cannot be treated as a thermodynamic potential.

In summary, the relativistic case requires a different filtering strategy.

\subsection{Relativistic eddy viscosity via Lagrange-d'Alembert principle}

We now illustrate with a specific example how to generate a family of closure terms.
We consider in particular the explicit closure proposed in \cite{celoraCovariantApproachRelativistic2021}, whereby
\begin{equation}
  \la T^{ab}\ra = T^{ab}(\tilde n,\tilde\veps,\tilde u) + \tau^{ab}=(\tilde \veps + \tilde p + M)\tilde u^a \tilde u^b + (\tilde p + M) g^{ab} + q^a \tilde u^b + q^b \tilde u^a + s^{ab}\;,
\end{equation}
and the closure terms collected in $\tau^{ab}$ are modelled via a first-order gradient expansion,
\begin{subequations}
\begin{align}
  q^a &= \theta_1 \tilde a^a + \theta_2 \tilde\perp^{ab}\nabla_b \tilde \veps + \theta_3 \tilde \perp^{ab} \nabla_b \tilde n \;,\\
  s^{ab} &= - \eta \tilde \sigma^{ab} + (\pi_1 \tilde\theta + \pi_2 \dot{\tilde n} + \pi_3 \dot{\tilde \veps})\tilde \perp^{ab} \;,\\
  M &= \chi_1 \tilde\theta + \chi_2 \dot{\tilde n} + \chi_3 \dot{\tilde \veps} \;.
\end{align}
\end{subequations}
Following \cite{celoraCovariantApproachRelativistic2021}, we write independent expansions for the equation-of-state residual $M$ and the isotropic stress residual $\tilde\perp_{ab}s^{ab}$, even though they contribute to the same total term through the combination $\zeta_i = \pi_i + \chi_i$.

We now \emph{choose} to generate these terms from a dissipation potential.
This amounts to rewriting the right-hand side of the action-variation expansion in \cref{eq:filtered_S_expanded} as
\begin{equation}
  \delta_\xi^{conv}\overline{S} - \delta_\xi^{conv}\tilde S_0 = \int_{\overline{\M}} \sqrt{-g}\,\tau^{ab} \nabla_a\xi_b \,\d^4x \;, \qquad \tau^{ab} = - \frac{\partial \R}{\partial \nabla_{(a}\tilde u_{b)}}\;.
\end{equation}
All the terms in the closure above are then uniquely generated by a potential of the form
\begin{equation}
  \R = \frac{\eta}{2}\tilde \sigma_{ab}\tilde \sigma^{ab} - \frac{\theta_1}{2} \tilde a_a \tilde a^a - \frac{\zeta_1}{2}\tilde \theta^2 - \tilde a^a (\theta_2 \nabla_a\tilde \veps + \theta_3 \nabla_a \tilde n) - \tilde\theta (\zeta_2 \dot{\tilde n} + \zeta_3 \dot{\tilde \veps}) \;.
\end{equation}

Writing the filtered action variation in terms of a dissipation potential effectively amounts to adopting a Lagrange--d'Alembert variational principle for the filtered model.
In essence, we choose to model the dynamics in two steps: (i) an ideal Lagrangian, evaluated on the filtered fields, is varied with respect to the resolved displacements; and (ii) a dissipation potential, a function of the ``rates'' of the displacement gradients, is varied with respect to those rates and contracted with the displacement gradients, yielding the virtual work of the dissipative forces.
The full equations of motion follow by balancing the conservative contribution against the dissipative one.
While alternative approaches exist (e.g.\ \cite{AnderssonComer2015actiondissipative}), we adopt this strategy here for its simplicity and because it provides a clear physical interpretation of the added closure terms.

This interpretation is made explicit by the resolved energy budget.
Using the filtered equations of motion (cf.\ \cite{celoraCovariantApproachRelativistic2021}), the evolution equation for the resolved energy density reads
\begin{subequations}
\begin{align}
  \dot{\tilde\veps} + (\tilde \veps + \tilde p)\, \nabla_a\tilde u^a &= \Pi - \nabla_a q^a \;,\\
  \Pi &= - M \tilde \theta - \tilde a_a q^a - s^{ab}\nabla_a\tilde u_b \;.
\end{align}
\end{subequations}
Here $\Pi$ is the rate at which energy is transferred from the resolved motion into $\tilde\veps$, with $\Pi>0$ corresponding to forward transfer and $\Pi<0$ to backscatter.
It is kept separate from the divergence of the energy flux $q^a$, which only accounts for transport across boundaries.
In terms of the dissipation potential, the transfer rate is
\begin{equation}
  \Pi = - \tau^{ab} \nabla_a\tilde u_b = \nabla_a\tilde u_b \, \frac{\partial \R}{\partial \nabla_{a}\tilde u_{b}} \;.
\end{equation}

\subsection{Optimal relativistic Smagorinsky}

We now specialise the above closure to the relativistic extension of the Smagorinsky model developed in \cite{celoraCovariantApproachRelativistic2021}; that is, out of the $10$ parameters of the closure above, we retain only $\eta$ and $\theta_1$.
Using the equations of motion, we find that, with respect to the ideal case, the energy equation is modified by the addition of the operator
\begin{equation}
  \Q  \doteq \theta_1\Q_{\theta_1} + \eta\Q_{\eta}  = \theta_1 \left(\nabla_a \tilde a^a - \tilde a_a\tilde a^a\right) + \eta \tilde \sigma_{ab} \tilde \sigma^{ab}\;,
\end{equation}
while the momentum equation is modified by
\begin{equation}
  \T  \doteq \theta_1\T_{\theta_1}  + \eta\T_{\eta} = \theta_1 \left(\tilde \perp_{ac}\tilde u^b \nabla_b \tilde a^c + \tilde\theta \tilde a_a - \tilde a^b \nabla_b \tilde u_a \right) - \eta \tilde \perp_{ac}\nabla_b \tilde \sigma^{bc}\;.
\end{equation}
Let $\tilde\Phi$ denote the set of resolved fields and $\tilde\L_0$ the differential operator describing the ideal part of the equations of motion,
\begin{equation}
    \tilde\Phi = \begin{pmatrix}
        \tilde n\;\\\tilde u^a\\ \tilde \varepsilon
    \end{pmatrix} \;, \qquad \tilde\L_0 = \begin{pmatrix}
        \tilde u^a \nabla_a & \tilde n \nabla_a & 0\\
        (\partial_{\tilde n}\tilde p)\tilde \perp^{b}_a\nabla_b & (\tilde p + \tilde \varepsilon)\tilde u^b \nabla_b& (\partial_{\tilde \varepsilon}\tilde p)\tilde \perp^{b}_a\nabla_b \\
        \tilde u^a \nabla_a& (\tilde p + \tilde \varepsilon)\nabla_a& 0
    \end{pmatrix} \;. 
\end{equation}
Collecting the closure operators above into 
\begin{equation}
  \O_{\theta_1}:\tilde\Phi \to 
  \begin{pmatrix}
    0 \\ \theta_1 \T_{\theta_1}  \\ \theta_1 \Q_{\theta_1}  
  \end{pmatrix} \;, 
  \quad
  \O_{\eta} :\tilde\Phi \to 
  \begin{pmatrix}
    0 \\  \eta \T_{\eta} \\  \eta \Q_{\eta} 
  \end{pmatrix}
\end{equation}
the optimality condition reads
\begin{equation}
  \begin{pmatrix} 
    \ip{\O_{\theta_1}}{\O_{\theta_1}} & \ip{\O_{\theta_1}}{\O_\eta} \\
    \ip{\O_\eta}{\O_{\theta_1}} & \ip{\O_\eta}{\O_\eta}
  \end{pmatrix}  \; \begin{pmatrix}
    \theta_1 \\\eta
  \end{pmatrix}^{optimal} = 
  \begin{pmatrix}
    \ip{\tilde\L_0}{ \O_{\theta_1}} \\
    \ip{\tilde\L_0}{\O_\eta} \\ 
  \end{pmatrix} \;.
\end{equation}

% Boom. Done.

This completes the formal development.

\section{Discussion}
\label{sec:discussion}

We have shown that covariant Lagrangian filtering previously developed in \cite{celoraCovariantApproachRelativistic2021} is compatible with well-developed variational formulations of relativistic fluids \cite{anderssonRelativisticFluidDynamics2021}, demonstrating that \emph{filtering at the action level is possible}. 
As the practical feasibility of covariant Lagrangian filtering has been demonstrated in \cite{celoraCovariantApproachRelativistic2024a}, our conceptually new theoretical construction paves the way for future  implementation for specific data. 
Furthermore, the construction suggests an optimal approach for tuning covariant data-driven closures. 
Although the resulting coefficients are inevitably calibrated on specific data, constructing the closure at the level of the action fixes its structure a priori, so that each term has a clear physical interpretation.
Given that different effective closure models are possible \cite{celoraHigherlevelLargeeddyFiltering2024a}, this has a significant impact on the physical interpretability of the corresponding numerical solutions, and in turn for understanding systematic errors that feed in to parameter inference.  

Our theoretical construction shows that the calibration of closure terms built at the level of the action can be regarded as a data-driven optimization problem. 
Problems of this type can be tackled with machine learning approaches.
However, as our goal is to understand the physics, we require transparency, traceability, and interpretability, which are typically hard to obtain from such approaches.
An interesting alternative is offered by the Sparse Identification of Nonlinear Dynamics (SINDy) approach  \cite{bruntonDiscoveringGoverningEquations2016,rudyDatadrivenDiscoveryPartial2017}, whereby the equations governing the nonlinear dynamics are approximated by a combination of candidate functions drawn from a given library by sparse linear regression.
While a direct application of SINDy in our context raises concerns regarding covariance, there are similarities in spirit, such as the idea of using appropriate data and an expansion of the operators to construct an interpretable model.
These and other aspects concerning the preparation of numerical data to inform the optimal closure coefficients will be discussed in future work.

The theoretical construction and explicit example presented here were  developed for the simple case of an unmagnetised, multi-constituent single-fluid model. 
However, a variational formulation of Lagrangian filtering paves the way for a number of relevant extensions. 
First, electromagnetic effects can be readily incorporated at the level of the action within a multi-fluid setting.
Second, since variational formulations of relativistic multiple interpenetrating flows are well developed \cite{anderssonRelativisticFluidDynamics2021}, our work opens up the possibility of constructing covariant multi-fluid closures for, e.g.,  relativistic superfluid turbulence.

Considerations of stability are also possible at the action level. The construction of the canonical energy, for example (see e.g.\ \cite{friedmanGenericInstabilityRotating1978,greenDynamicThermodynamicStability2014,prabhuVariationalPrincipleAxisymmetric2016}), allows for linear stability calculations in the abstract, even when the closure model cannot be interpreted in a standard form. Such stability considerations are essential for the development of a practical closure model for numerical use.

\begin{acknowledgments}
TC was supported through the Spanish program Unidad de Excelencia María de Maeztu CEX2020-001058-M, as well as by a postdoctoral contract of the Margalida Comas programme (ref. POSTDOC2025-046), funded by the Conselleria d'Educació i Universitats (Direcció General d'Universitats, Recerca i Ensenyaments Artístics Superiors) of the Government of the Balearic Islands and co-funded by the European Union through the European Social Fund Plus (ESF+), ESF+ Programme of the Balearic Islands 2021-2027.
IH acknowledges support from STFC in the UK via grant number ST/Y000811/1.
NA acknowledges support from STFC in the UK via grant number ST/V000551/1. 
\end{acknowledgments}

\bibliography{sample2}

\end{document}